# Neuroscience-inspired quantum-classical neural networks with the large-scale integration of tunneling memristors and superconductor-ionic quantum memory

**Authors:** Osama M. Nayfeh, Ph.D.[1][†]

**Affiliations:** [1] Basic and Applied Research Division, Code 71780

Cyber/Science and Technology Department

Naval Information Warfare Center (NIWC) Pacific

Naval Base Point Loma, San Diego, CA 92152 USA

[†]**Corresponding author:** osama.m.nayfeh.civ@us.navy.mil; (619) 553-2770

## Abstract

Hybrid quantum-classical neuron technologies are critical for implementing advanced neuroscience-inspired quantum-neuromorphic systems for creating quantum neural processors. We therefore examined using advanced simulations guided from experiments of hardware neurons, the large-scale action of networks formed with larger-scale integration of tunneling memristors and superconductor-ionic quantum memories. We start the analysis ranging from their experimental ability to produce a wide range of neuroscience types of time dependent spiking patterns (burst, tonic, resonant, adaptive, chaotic, hybrid, etc.) and that when networked to 50 neural units with calibrated non-volatility, resemble a transition from individual to brain wave neuroscience inspired activity as evidenced from the time and frequency dependent responses and synchronization. We analyze the training and learning operations occurring when small signal stimulus signals are injected and we provide an approach on how these large-scale properties are integrated in the development of quantum-classical brain inspired networks in the quantum regime where neuron-qubit memory effects are apparent in the response of experimental networks- and this guides us in performing calculations and comparing with open-system dissipative mean field quantum master equation and semiclassical Keldysh quantum field theory models- and we analyzed the levels of recallable associative neural memory, and reconfigurability of the attractor engrams for larger networks increasing in scale to 120 of the hybrid quantum-classical neurons; providing a way of performing advanced neural quantum processing where problems are directly mappable to the neural network’s learned Hamiltonian parameters and we apply this to language generation functions with synaptic network activity and qubit states. This design enables large-scale intelligence systems with quantum information processing capabilities- bridging the gap with biological neural networks- and ushering in the age of quantum neural processors capable of solving complex quantum-neuromorphic problems with hardware defined quantum neural states.

## Introduction

There has been phenomenal and groundbreaking progress on the research and development of synthetic hardware neuron circuits able to produce complex functions of biological neurons *(1-*

*5)* and advances are being performed by us and other researchers to understand large-scale network action. Moreover, there is a requirement to provide energy efficiency and ways to directly integrate non-linear and quantum physics properties so that intelligence tools are not constrained to data center scale resources and also to develop ways to interface biological and hardware neural networks to assist in the treatment of neurological conditions and provide ways to interface biological and hardware intelligence. The key benefits of hardware neuron approaches are, thus in (i) resolving the separation between logic and memory as hardware neurons leverage built-in memory effects and (ii) hardware neurons operate with spiking dynamics i.e. bursts of energy where energy efficient neural computational processes are possible (iii) feedback oscillator circuits inserted with quantum memories and tunneling memristors provide intrinsic non-linear and quantum information physics for performing adaptive and itinerant spiking actions and quantum computational functions. Also, (iv) their continuous analog nature is compatible with what leading neuroscientists are asserting is a critical feature of brain behavior *(6-12)*. (v) When operating with true quantum information processing capabilities, their ability to process information with hardware produced quantum neural states provides an emerging system for solving complex many body quantum mechanical problems at large scale and (vi) this integration provides a straightforward way of upgrading the networks also with optical and quantum optical capabilities for leveraging larger neural quantum state spaces and use of advanced quantum fields with inter-neuron connectivity. Therefore, it’s critical to design and examine larger scale networks of hybrid quantum-classical neurons with simulations guided from experimental hardware measurements.

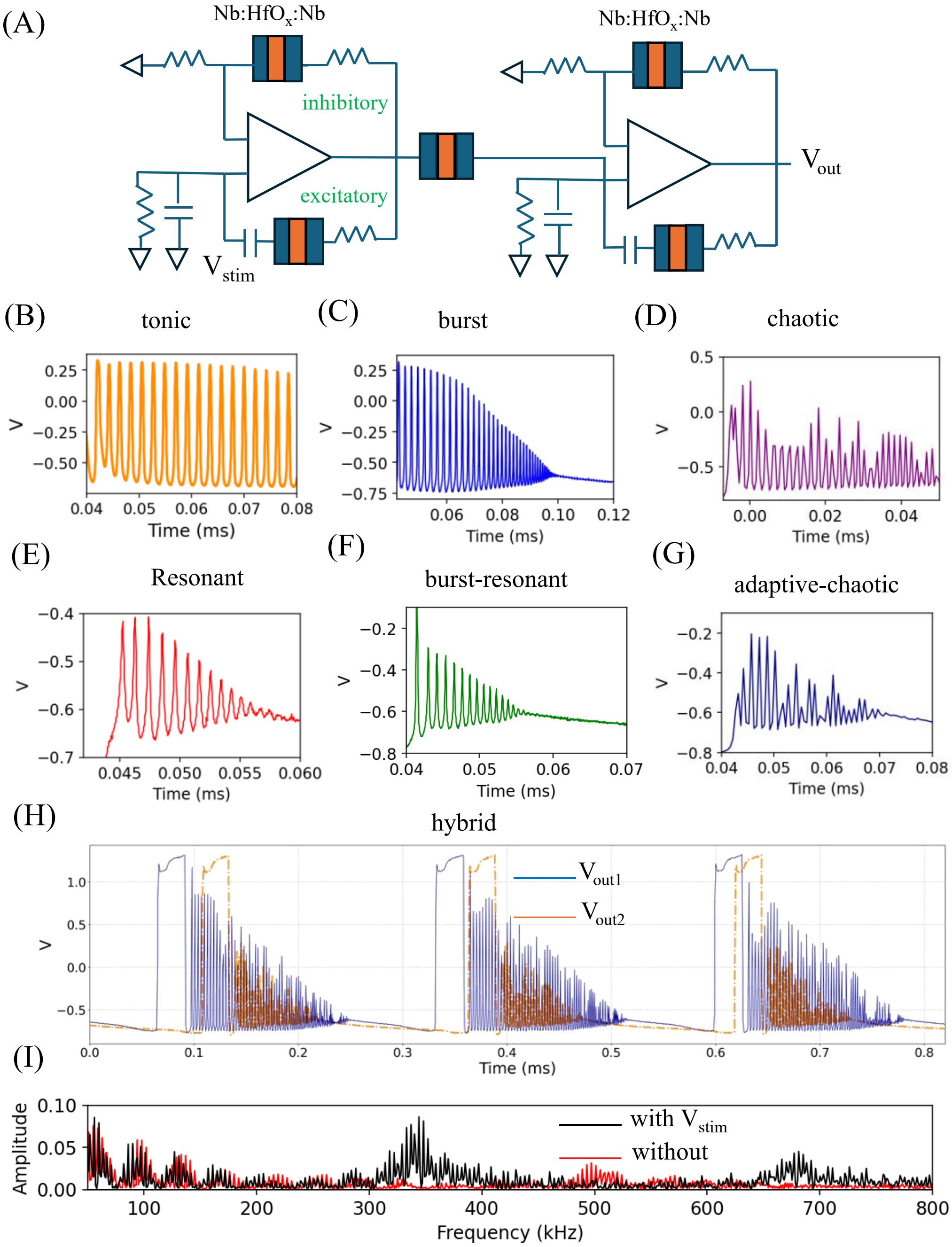

**Figure 1:** Experimental action in hardware neurons circuits (A) with quantum tunneling memristors producing diverse spiking modes (B-G) and (H) hybrid modes with balance of the inhibitory and excitatory neuronal response and (I) measurements of the frequency response.

We first experimentally analyze the large-scale response of building block brain inspired neural networks formed with neural networks (four neuron units) that incorporate tunneling memristors and superconductor-ionic memories; starting from a brief review concerning with aspects of our prior work in *(1-3)*, but going forward here specifically as it pertains to scaling up by performing advanced simulations guided from experimental hardware measurements- to large levels of up to 120 quantum-classical neurons and 150 memories (neuronal and synaptic) and the incorporation of logic gate functions that provides for in-situ learning of both spiking patterns that enable the emergence of wave oscillations in the response. We then, guided from hardware experiments- derive a quantum model suitable for predicting the behavior of large-scale networks; and make use of open-dissipative quantum master mean field and Keldysh field theory approaches to calculate the response of larger scale quantum-neuromorphic networks with up to 120 quantum-classical neurons operating in the superconductor-ionic regime. This provides the ability for us to implement a method of language generation using the synaptic memory network connectivity and the neuron qubit states- through the correlation of the coherence levels and neural spiking modes.

## Collective action and learning operations in quantum-classical hardware neuron networks

We start our analysis of larger-scale quantum-classical artificial neurons that use neuronal spiking control of qubit states, by first reviewing and examining further here in detail the response of small-scale neurons and their ability to produce the diverse spiking modes that are critical for controlling the quantum behavior of the qubit states when operating in the quantum neuron regime.

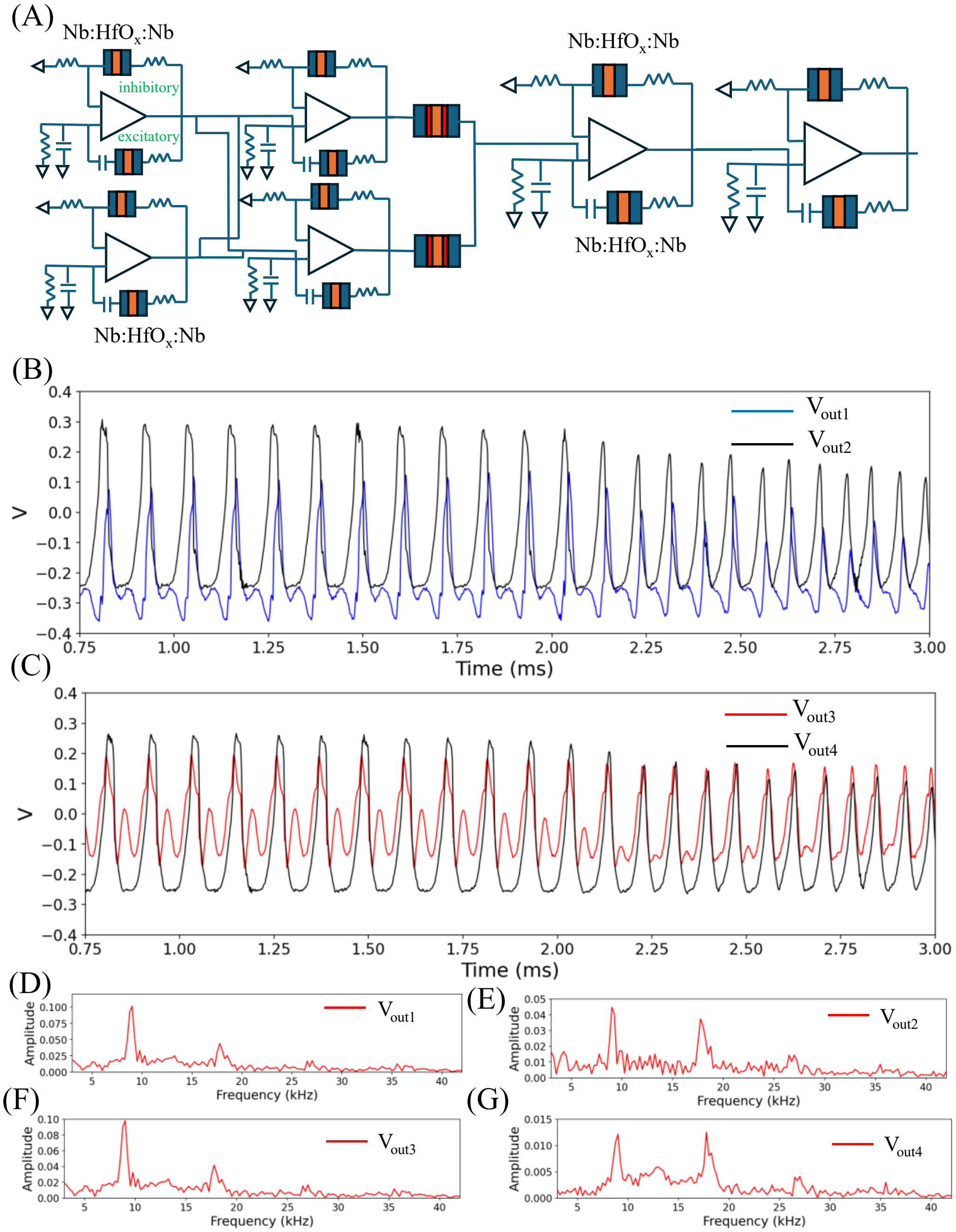

**Figure 2:** Experimental collective action of larger scale (A) hardware neurons with quantum tunneling memristors measured at 4 distinct nodes in the time domain (B,C) that produce a collective oscillatory behavior and (D-G) the frequency response with characteristic peaks

We also show now the time and frequency response when going to larger 2x2 networks and the coordinated response has strong signs of the emergence of neuroscience-inspired wave oscillations i.e. peaks at certain frequencies- indicative of a transition from spiking to collective action. As shown in Fig. 1(A-G), through careful voltage and current biasing of the neuron; we isolated neuroscience inspired- tonic, burst, chaotic, resonant, adaptive-and various hybrid modes, where in Fig. 1(H,I) presents the time and frequency response for multiple cycles with real-time tuning of the response demonstrating the neuroscience-inspired variability- and then as shown in Fig. 2(A) at the large scale, also through experimental measurements and examination of both the time and frequency dependent characteristics where the response starts to transition to a wave nature due to collective action and clear first and secondary peaks in the frequency response are pronounced. Fig 2(B-G) shows the outputs at 4 primary nodes in frequency where the emergence of clear primary and secondary peaks is indicative of the transition to wave behavior.

We also examine further the qubit trajectories when operating in the quantum regime i.e. when the superconductor-ionic memories are cryogenically cooled to the superconducting state as that’s relevant to examining the impact of scaling to larger networks and the development of a language model- where the building blocks provide confidence in predicting the larger scale network behavior. Examining now, specifically with injection signals that are designed to result in learning behavior of the quantum Hamiltonian and dynamical changes of the neuron qubit state trajectories- effectively the quantum neural state; influenced from memory effects due to the ionic reconfiguration that’s directly observable through experimental measurements as seen in Fig. 3(A,B) where inhibitory stimulus signals are injected in order to influence the collective behavior.

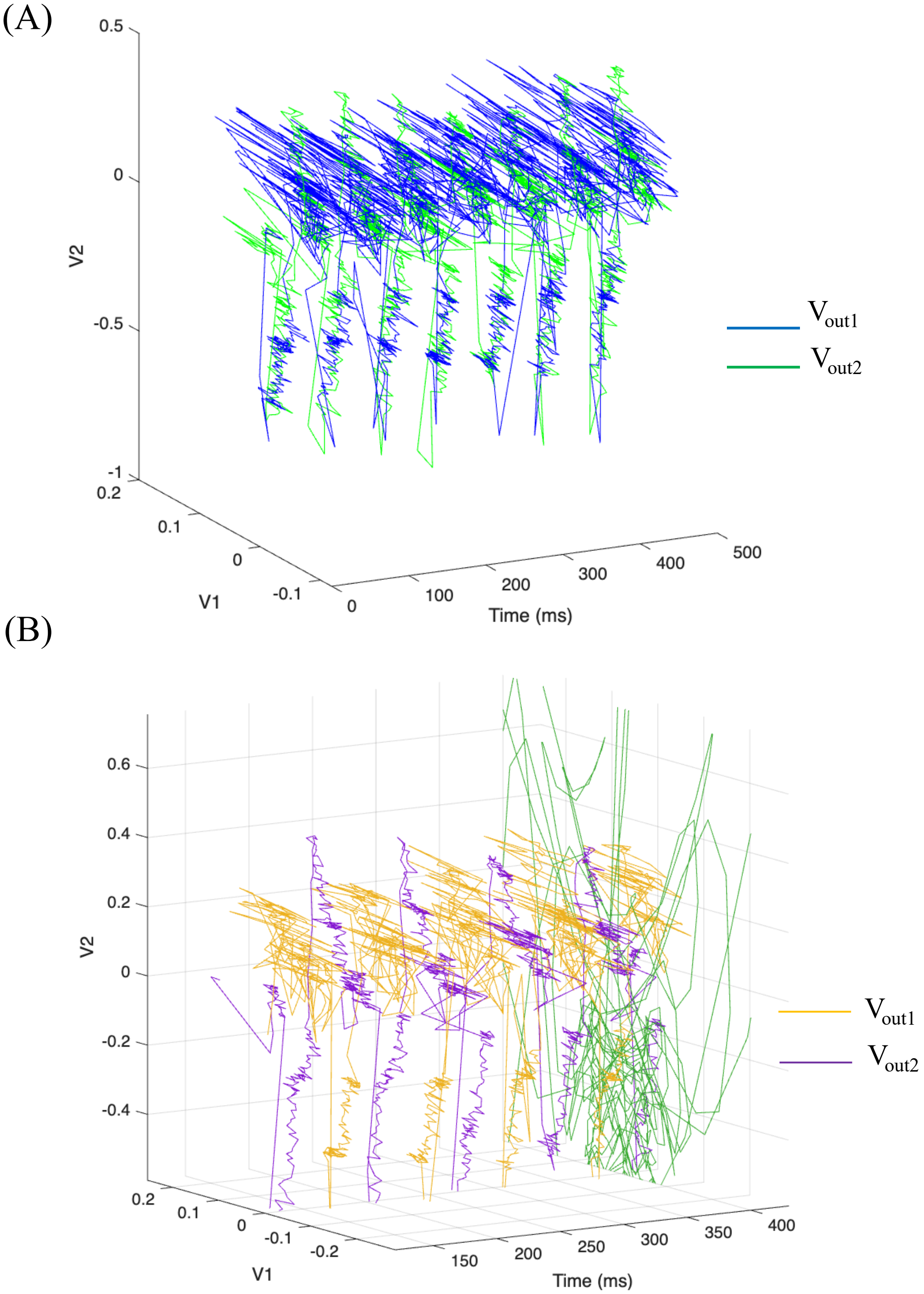

**Figure 3:** Transition to a quantum neuron network: Sequential measurements (A,B) with application of a stimulus drive and showing the nature of the qubit states and the emergence of memory enabled learning processes that influence the network’s coordinated response.

# Advanced simulations guided from measurements of larger scale neuronal network behavior

We now scale up and optimize our simulations and experimental measurements that demonstrate the ability for hardware artificial neurons to produce some biological inspired spiking responses with adaptive-itinerant and hybrid burst and chaotic modes; where the former is useful for directing qubit state trajectories. Our model analysis reveals how the inhibitory and excitatory dynamics of the feedback coupled tunneling memristors are critical components for enabling such a variety of modes due to non-linear bifurcations occurring in a coupled non-linear differential equation model that we derived for the entire hardware neuron. In examining at large-scale, we expand our model that consists of coupled non-linear differential equations for the full circuit response and coupling, taking account the appropriate memristor dynamics and quantum physics.

Fig. 4(A) shows the topology in a 4x4 neural network where each neuron building block has two inserted memristors with the positive feedback loop’s being of reduced non-volatility than that in the negative feedback loop. The synaptic coupling elements are also tunneling memristors of high non-volatility. Fig. 4(B) shows the topology expanded to 5x5, thus containing 25 artificial neurons and 50 neuronal tunneling memristors and 100 synaptic memristors. Fig. 4(C) takes this further and shows a layout topology with 50 quantum-classical neurons interfaced with memories in the proper configuration for performing logic operations, in this case AND, and the impacts of excitatory and inhibitory dynamics (*13-19)* in enabling various spiking modes as in Fig. 4(D).

Expanding from the experimental measurements that showed the emergence of collective wave oscillations in the frequency response, we simulate the action of larger networks as shown in Fig. 5(A) that presents the memory dynamical state variables for all 75 tunneling memristors when an analog stimulus signal of decreasing amplitude at a frequency of 100 Hz is applied to the neuronal network. The response and that of the voltage output Fig. 5(B,C) shows consistent behavior to the experimental response with now a strong collective oscillatory action that takes characteristic frequencies at certain times that match with the stimulus signals, providing evidence of the learning properties that adjust the memory state variables to achieve certain properties where examples of the memory attractors and frequency response are shown in Fig. 5(D,E).

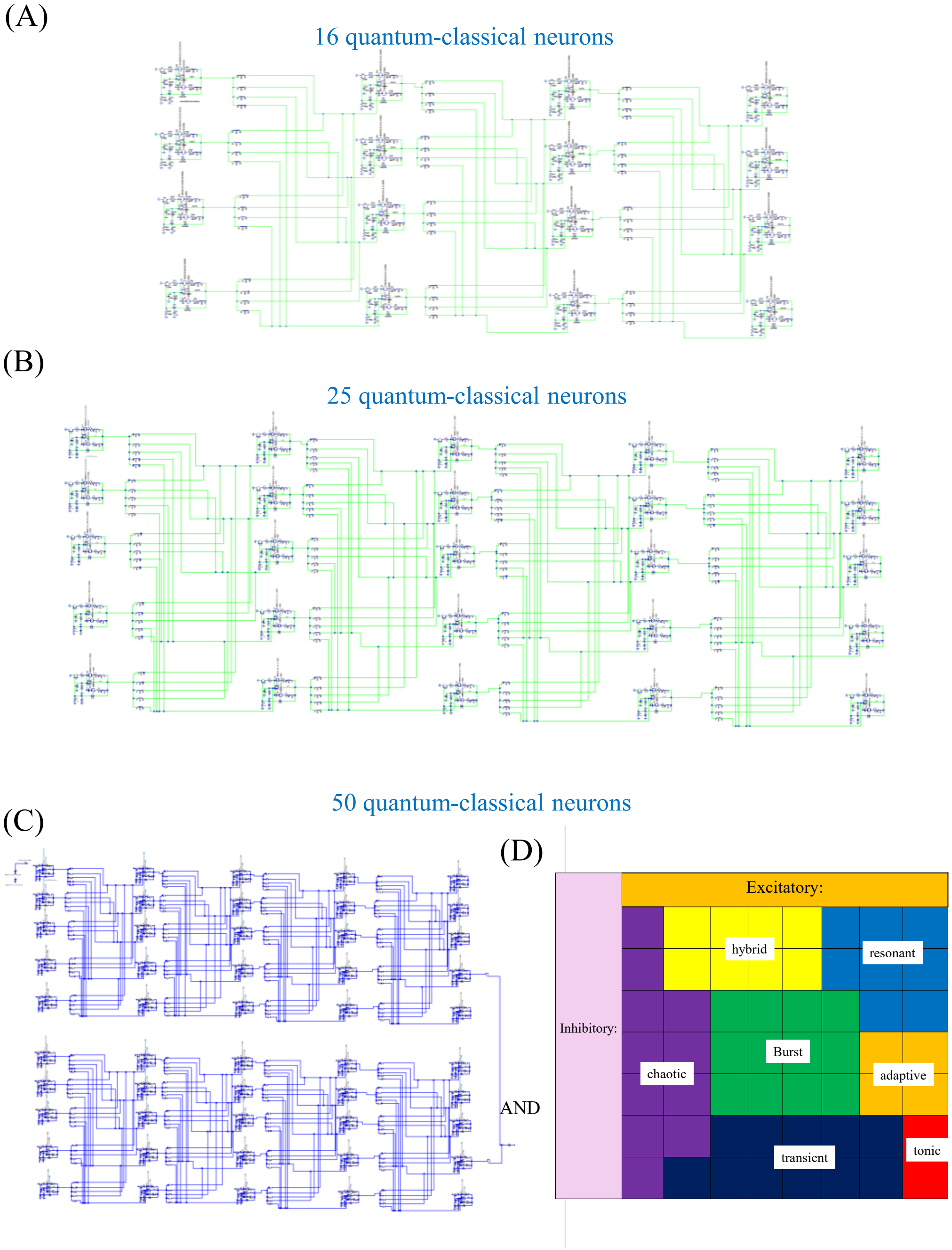

**Figure 4:** Design of a larger-scale neural network learning circuit increasing complexity to (A) 16 quantum-classical neurons i.e. 4x4 (B) 25 quantum-classical neurons, 5x5 and (C) a topology of two sets of 5x5 neurons with a logical AND integrating 50 neurons. (D) Visual description of how physical tuning of the inhibitory and excitatory dynamics enables the emergence of various regimes of spiking modes due to bifurcation in the non-linear response.

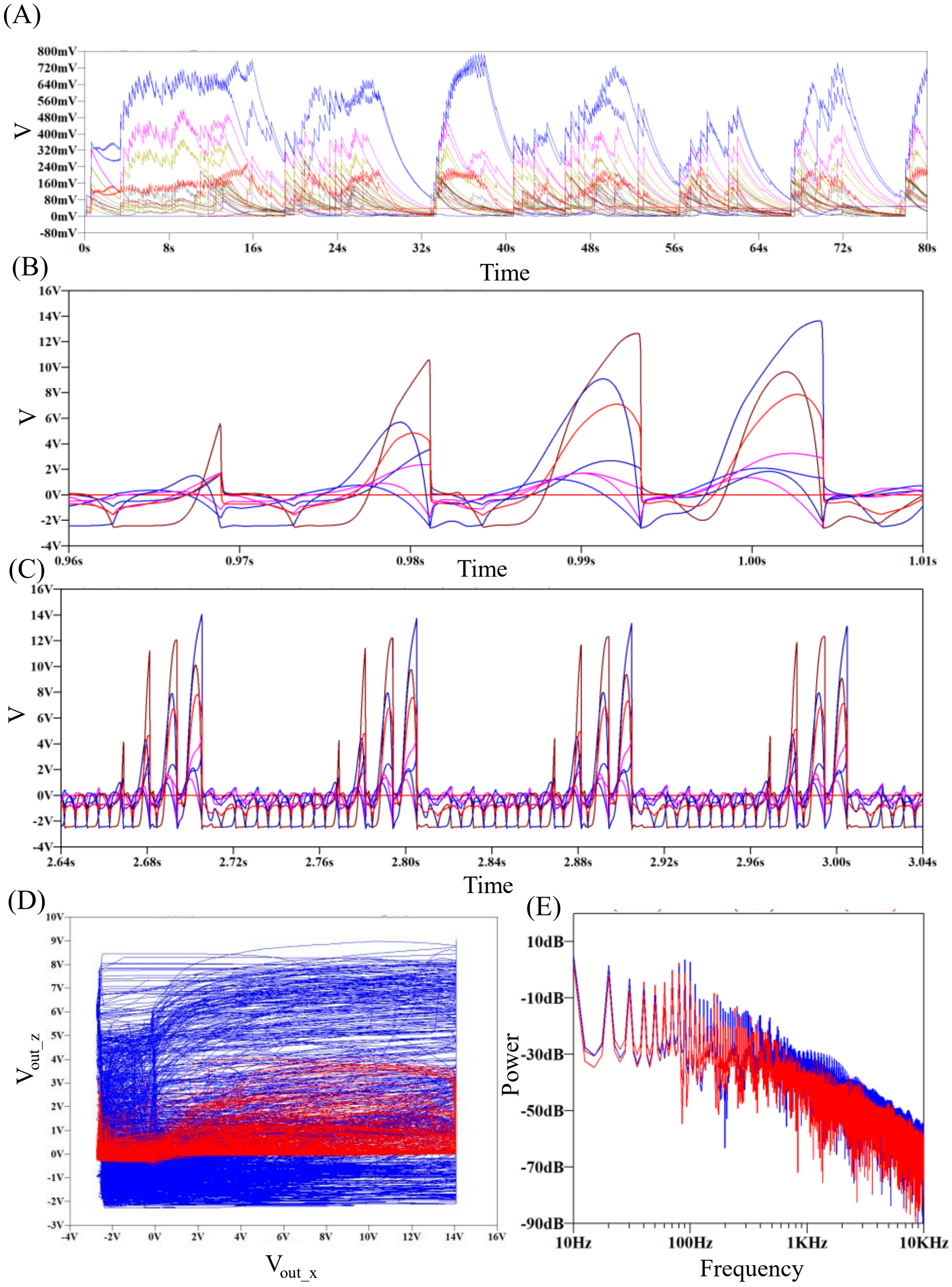

**Figure 5:** Simulated output response of the circuit shown in Figure 4 of (A) the memory state variables training and learning from the injected stimulus signal and (B, C) arriving at an oscillatory brain wave type of response at around a second of duration where the individual output voltages produce synchronization and logic gate action is evident. (D) Attractor modes with collective memory states as in neuroscience engrams and (E) the frequency response.

## Field stabilized quantum-classical neuronal memory across the synaptic lattice networks

In order to examine the response of an increased number of quantum-classical neurons operating with burst-spiking mode excitation and stimulus in conjunction with the learning operations enabled by coupling with synaptic types of memories *(20-23)*, we calculate using both the approaches of direct coupling of quantum master equations up to 120 units that provides for the ability of checking for coordination in the response. Essentially, our experimental system provides a way to express this action in quantum-classical hardware, and these calculations provide for target points for what is possible directly with quantum neural state systems. For the master equation approach, we expand on our previous research in *(1,2)*, where a burst-spiking driven Hamiltonian is now derived and solved for the case of a large number of interacting quantum-classical neurons where the total quantum neuron lattice Hamiltonian is:

$$H_{quantum-neuron-lattice}(t,\theta) = \sum_{k=1}^{120}\left(H_{neuron_{qbit},k}(t,\theta) + H_{synaptic-network,k}(t)\right) \quad (1) \text{ and}$$

$$H_{neuron_{qbit}}(t,\theta) = \sum_{k}^{N}\left(-gsin\left(\frac{\theta_k}{2}\right)\left(\sigma_{ge}^{\dagger}a + a^{\dagger}\sigma_{ge}\right) - Acos\left(\frac{\theta_k}{2}\right)\left(\sigma_{ge}^{\dagger} + \sigma_{ge}\right)\right)v_{neuron}(t) \quad (2)$$

and in this work, the reconfigurable parameter that is connected to the burst-spiking modes, $\theta_k$ is a crucial element later in enabling reconfigurability of the collective memory modes i.e. analogous to engrams in neuroscience. And the global coordinated network is governed by the learning Hamiltonian that accounts for the coordinated connections in the system and synaptic weights $W_{jk}$:

$$H_{synaptic-network}(t) = \sum_{j=1}^{120}\sum_{k=1}^{120}\left(W_{jk}a_j^{\dagger}(t-\tau)a_k(t)\right) \quad (3)$$

Combining, yields, the decoupled local mean-field Hamiltonian:

$$H_{hybrid_quantum}(t) = \sum_{k=1}^{120}H_{neuron_{qbit}}(t,\theta_k) - \sum_{j=1}^{120}\sum_{k=1}^{120}\left(W_{jk}\langle\hat{X}_j(t-\tau)\rangle\right)(a_k + a_k^{\dagger}) \quad (4)$$

Descriptions are then solved numerically with the python framework for performing numerical integrations, and certain extractions are performed to evaluate the associate memory, entanglement density where properties are correlated to the reconfigurability and the impact on the resulting quantum field across the neuronal lattice and its impact on the coordinated qubit states in the interacting network. To gain confidence, in this approach we compare with a Keldysh-Schwinger framework considered here, for approximating the response of this larger scale quantum neuron lattice, we account for aspects of quantum field theory and the non-equilibrium driving, and we map the network onto a closed-time contour with a path integral function approach and track states across time using the partition function over a 120-node network where the Keldysh action: $\mathcal{S}_{Keldysh} = \mathcal{S}_{coherent} + \mathcal{S}_{dissipative} + \mathcal{S}_{synaptic-network}$ (5) is decomposed into the main components that take into account the qubit states as well as the interactions with the driving fields generated from the neuronal spiking backbone tunneling circuit, effectively a quantum optical approach: $\mathcal{S}_{coherent}$, $\mathcal{S}_{dissipative}$, and $\mathcal{S}_{synaptic-network}$ that are extracted from the Hamiltonian in terms of operators from $\sigma_{ge}$, $a$ and $\sigma_{ge}^{\dagger}$, $a^{\dagger}$ and the transition rates $g$ and $\gamma$, that are then called when performing the Keldysh path integral contours. The Keldysh path integral equation for the full 120-qubit-neuron lattice is therefore expressed and where the individual components of the Keldysh actions in continuous-time integral notation are:

$$\mathcal{S}_{coherent} = \sum_{k=1}^{120} \int dt \left[ \alpha_{+,k}^{*} i \partial_t \alpha_{+,k} - \alpha_{-,k}^{*} i \partial_t \alpha_{-,k} \right] - \sum_{k=1}^{120} \int dt \left[ H_{neuron_{qbit}} \left( \alpha_{+,k}, \alpha_{+,k}^{*}, t, \theta_k \right) - H_{neuron_{qbit}} \left( \alpha_{-,k}, \alpha_{-,k}^{*}, t, \theta_k \right) \right] \quad (6)$$

$$\mathcal{S}_{dissipative} = i\gamma \sum_{k=1}^{120} \int dt \left[ \alpha_{+,k} \alpha_{-,k}^{*} - \frac{1}{2} ( \alpha_{+,k}^{*} \alpha_{+,k} + \alpha_{-,k}^{*} \alpha_{-,k} ) \right] + i\gamma (2\bar{n} + 1) \sum_{k=1}^{120} \int dt [ \alpha_{+,k} - \alpha_{-,k} ) ( \alpha_{+,k}^{*} - \alpha_{-,k}^{*} ) ] \quad (7)$$

$$\mathcal{S}_{synaptic-network} = \sum_{j=1}^{120} \sum_{k=1}^{120} \int dt \, W_{jk} [ \alpha_{+,j}^{*} (\mathrm{t} - \tau) \alpha_{+,k}(t) - \alpha_{-,j}^{*} (\mathrm{t} - \tau) \alpha_{-,k}(t) ] ] \quad (8)$$

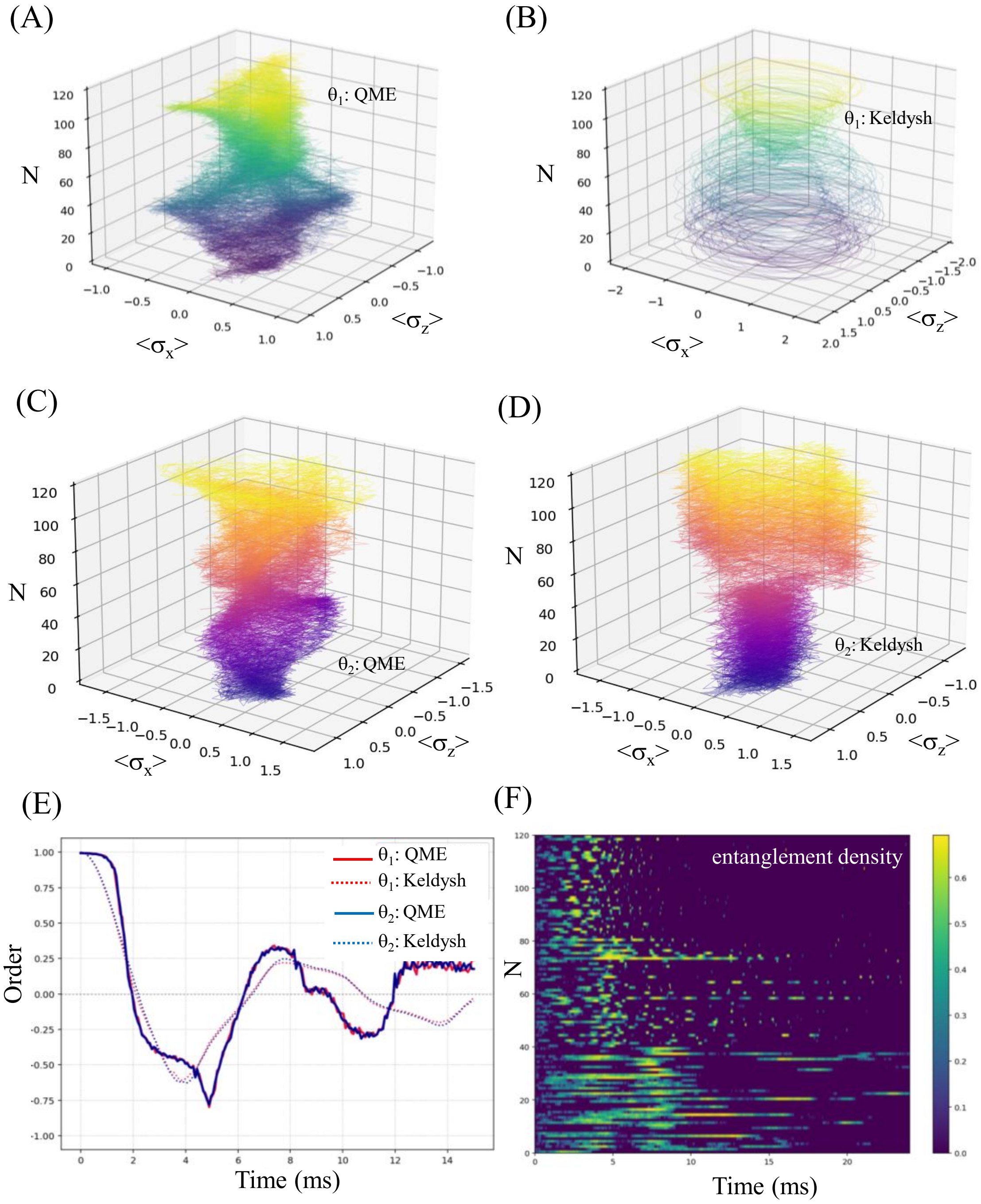

**Figure 6:** (A) Mean field quantum master equation calculations for N=120 quantum-classical neurons demonstrating the modulation with the degrees of freedom of $< \sigma>$. (B) Comparison with Keldysh semiclassical formalism and (C-D) for the case of varying the level of reconfigurability through $\theta$ (E) and the degree of order of the memory engrams for both the QME and Keldysh cases spanning the burst neural time and (F) the local entanglement density.

Where the classical and quantum field rotations are introduced:

$\alpha_{cl,k} = \frac{\alpha_{+,k} + \alpha_{-,k}}{\sqrt{2}}$ (9), and $\alpha_{q,k} = \frac{\alpha_{+,k} - \alpha_{-,k}}{\sqrt{2}}$ (10) and the synaptic mean field is:

$\mathcal{S}_{synaptic-network-mean-field} = \sum_{k=1}^{120} \int dt \, \alpha_{q,k}^{*}(t) \left( \sum_{j=1}^{120} W_{jk} \langle \hat{X}_j (t - \tau) \rangle \right)$ (11) Taking the derivative of the total action $\frac{\partial S}{\partial_q^{*}} = 0$ (12) with respect to quantum variations and mapping to a pair of coupled nonlinear differential equations that are readily solved and expressed with notation as:

$$\frac{dX_k}{dt} = -\frac{\gamma}{2}X_k - gY_k + \xi_{X,k}(t) \qquad (13) \text{ and}$$

$$\frac{dY_k}{dt} = -\frac{\gamma}{2}Y_k + gX_k + \left(\sum_{j=1}^{120} W_{jk}X_j(t-\tau)\right) + A\cos\left(\frac{\theta_k}{2}\right)v_{neuron}(t)\xi_{Y,k}(t) \qquad (14)$$

Where $\xi_{X,k}(t)$ and $\xi_{Y,k}(t)$ are the dissipative variance in a gaussian function format. Fig. 6(A-D) demonstrates both the QME and Keldysh approaches and the resulting collective memory states. Fig. 6(E,F) are the extracted coherence order across the time duration and entanglement density.

## Application to a hybrid attention mechanism with the quantum-classical neuron network

As one possible example of an application of this neuroscience-inspired quantum-classical network, especially with the synaptic network field produced neuronal memory states, the larger scale networked quantum-classical neurons with synaptic connections are now explored in the use of a neuroscience inspired attention mechanism for large language modeling applications *(23-26)* through the established synaptic connectivity matrix $< W_{jk} >$ that is a quantum-classical parameter influenced by the qubit states $< \sigma_{ge} >$ in the network and the response of the spiking oscillator backbone through expectation value potential. Taking the memory state dynamical state variables into account i.e. due to ionic motion- that are connected with the nonlinear dependence on voltage and considering a variable volatility and the expressions for a calibrated memory resistance in the cryogenic temperature regimes where there is a variable level of memory retention that sets the spiking mode - see Fig. 7. The differential equations 15-17 derived for the neuron are updated with feedback from the qubit states through the Ehrenfest expectation of $< \sigma_{ge} >$ and weight of the synaptic networks $\sum_{j=1}^{120} < W_{jk}(t-\tau) > v_1^{(j)}(t)$, where $v_1^{(k)}(t)$ are neuron outputs.

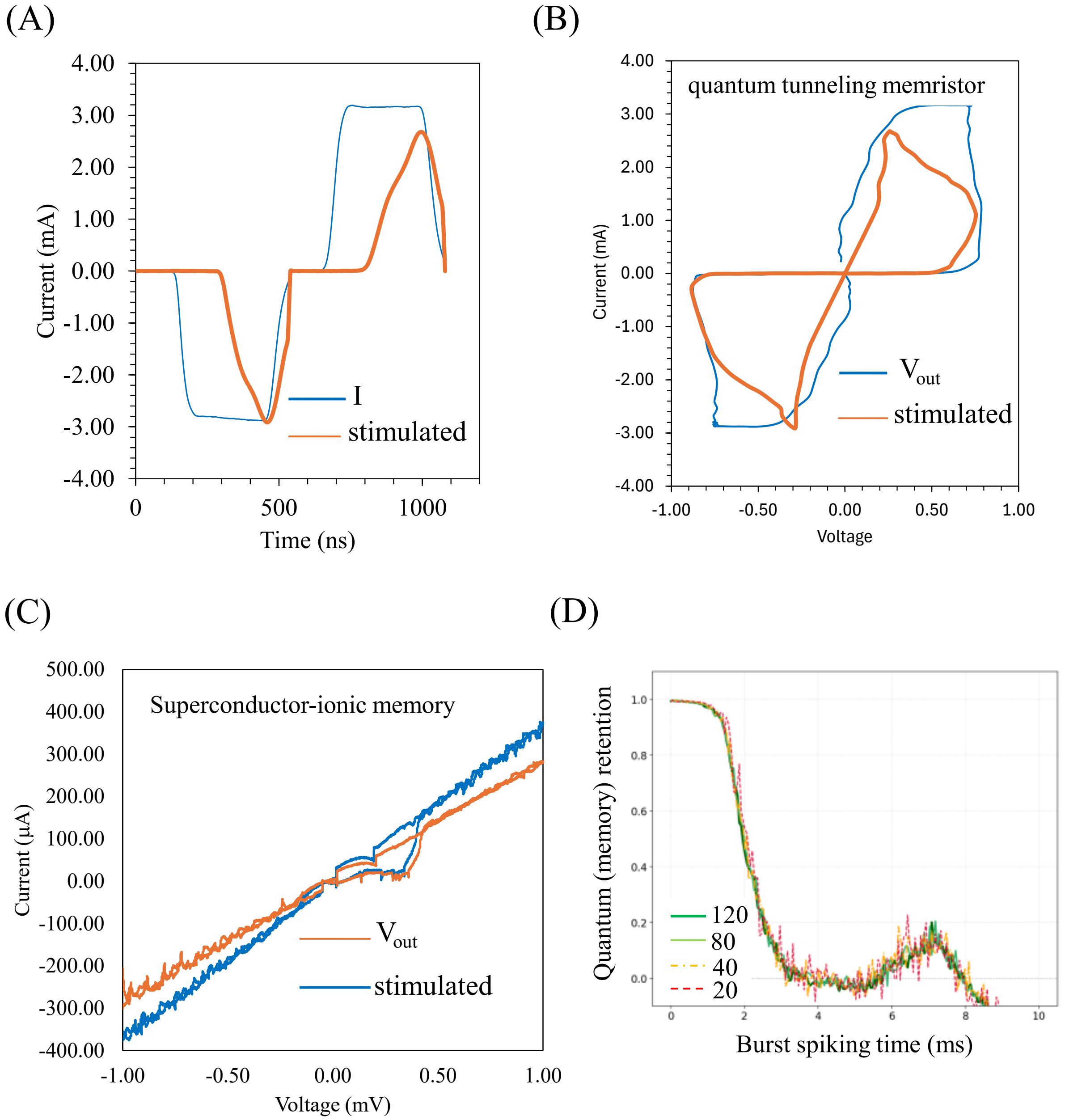

**Figure 7:** (A) Current vs. time response with and without external stimulation for the case of quantum tunneling memory and the dynamical response including the (B) memory hysteresis. (C) In the superconducting regime where the superconductor-ionic response and the impact of the stimulus signal is apparent *(1,2)* and (D) demonstrating how these pieces come together to result in a quantum memory retention action optimal at fast burst spiking and with increasing the quantum-classical neuron count from 20 to 120 total contributes to stabilize the memory.

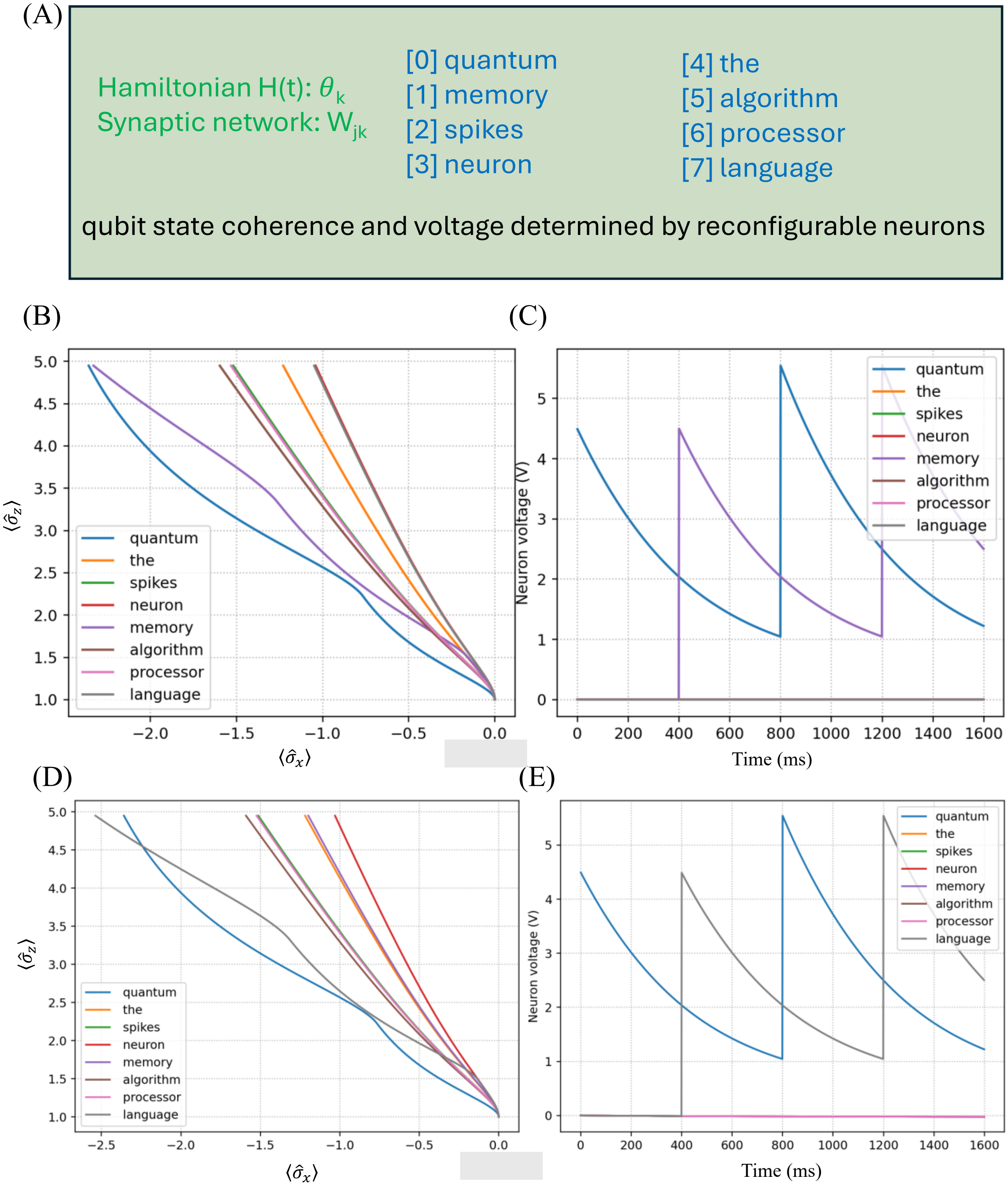

**Figure 8:** Application to (A) language modeling where the Hamiltonian and synaptic network resulting from the quantum-classical response enables through the qubit state coherence and voltage modes, the transition from (B-C) the words ‘quantum memory’ to ‘quantum language’.

The memory dynamical states are $\frac{dx_{Mem}(t)}{dt} = \lambda[\eta_1 \sinh(\eta_2 v(t)) - \frac{f(v,x,T)x_{Mem}(t)}{\tau_nonvolatile}]$ (15) and the resistance $R_{memory}(t) = \frac{v(t)}{\left((1-x_{Mem}(t))\alpha\left[1-e^{\beta v(t)}\right]+x_{Mem}(t)\gamma \sinh(\delta v(t))\right)}$ (16) where the second order differential equation is $\frac{d^2 v_1^{(k)}}{dt^2} + \left(\frac{R_{Mem2}(t)}{R_3} + \frac{C_1}{C_2} + \frac{dR_{Mem2}(t)}{dt} C_1 + \frac{R_{Mem1}(t)}{R_4}\right) \frac{1}{R_{Mem2}(t)C_1} \frac{dv_1^{(k)}}{dt} + \left(\frac{1}{R_3 C_2} + \frac{1}{R_3} \frac{dR_{Mem2}(t)}{dt}\right) \frac{1}{R_{Mem2}(t)C_1} v_1^{(k)} + < \sigma_{ge} > v_1^{(k)} + \sum_{j=1}^{120} < W_{jk}(t - \tau) > v_1^{(j)}(t) = 0$ (17).

Each node of the network Fig. 8(A) has the role of a unique word token expression e.g. $node_{\#1}$=quantum, $node_{\#2}$=memristor, $node_{\#3}$=spikes. In this approach, words semantic meaning are encoded in $\theta_k$. The attention weights track how words relate to each other grammatically and contextually and stored in the conductance measures of the superconductor-ionic memories acting as synapses through $< W_{jk}(t - \tau) >$ and an example output is shown in Fig. 8(B,C). Basically, by attributing nodes to certain words, tracking the subsequent node’s response generates the next word. The quantum-classical aspect derives from equation 17 where the spiking is influenced by the qubit states and synaptic memory through the quantum mechanical Hamiltonian of the superconductor-ionic quantum memories. As an example, a spike is initiated at $node_{\#1}$ representing the word quantum and this induces a spike at $node_{\#3}$ representing the potential for the next word becoming ‘quantum memory’ through the synaptic network connection; and with reconfiguration results in ‘quantum language’. Achieving this provides a way of thinking about how to interface biological neural networks, with hardware neural network systems as illustrated in Figure 9.

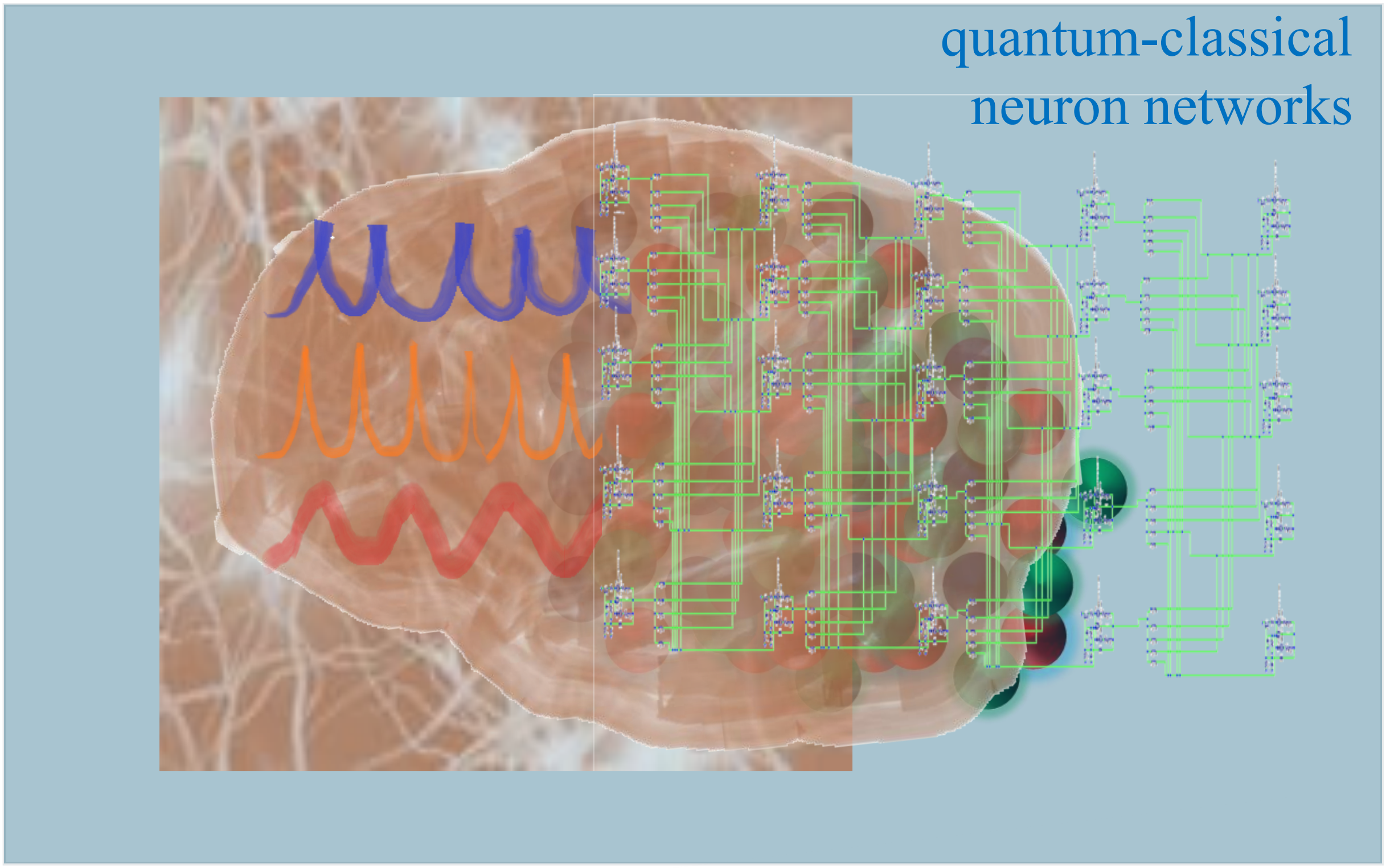

**Figure 9:** Illustration of our quantum-classical neuron networks and the relation to neuroscience.

## Conclusion

We examined the operation of larger scale memory enabled spiking neuron circuits and their experimental ability to produce a wide range of neuroscience types of spiking modes that when expanded to larger scale, the coordinated activity resembles strongly brain wave neuroscience inspired activity with pronounced oscillations. We then examined closely, through mathematical modeling and detailed simulations guided from experimental measurements of hardware, with a calibrated model at the memory dynamics of all the memories involved in the neural network style of interconnection with up to 50 neurons and 150 memories, consisting of both neuronal memories with varying non-volatility and synaptic memories, to examine the mechanisms of the response to stimulus signals, training and learning operations, and the use of logic operations on these neural waves to generate excitation signals where the Hamiltonians of the driven qubit neurons may effectively participate in the learning operations. Lastly, we discussed our recent results on how cryogenic cooling provides a handle on tuning the nonvolatility and switching dynamics of the memories and we analyzed the operation at large scale with 120 integrated quantum-classical neurons with superconductor-ionic quantum memories, where an open dissipative Keldysh type of quantum field theory model was required. We presented then an approach that quantum-classical neural networks with large scale integration of tunneling memristors and superconductor-ionic quantum memories implement language generation.

**Acknowledgments:**

We’re grateful for the NIWC Pacific information technology and laboratory infrastructure. This manuscript is a tribute to Prof. Sir Anthony Leggett, who was an inspirational mentor especially when the author was a member of the University of Illinois at Urbana-Champaign community.

**Funding:** This work was funded by Naval Information Warfare Center (NIWC) Pacific. Distribution Statement A. Approved for public release: distribution is unlimited.

**Competing interests:** OMN declares US Patents (1) “Reconfigurable, tunable quantum qubit circuits with internal, nonvolatile memory”, US Patent 9,755,133B1. (2) “Quantum computer based method for analyzing cyber data and spectra while performing optimization based on the analysis”, US Patent US11,373,112B2. (3) “Quantum memory device and method”, US Patent US9385293B1. (4) “Advanced process flow for quantum memory devices and Josephson junctions with heterogeneous integration”, US Patent 9,455,391B1. (5) “Synthetic neurons and networks with feedback quantum tunneling memristors”, US Patent Application 20260154542. (6) “System and method for secure information packet generation using classical and quantum neural network hardware” US Patent Application 19/725,547. (7) “Multifunctional Quantum Node Device and Methods”, US Patent Application US20210020821A1. (8) “Quantum computing with photonic/ionic tuning of entanglement”, US Patent US10,133,986B1.

**Data and materials availability:** All data are available in the main text or supplementary materials. Several videos are included in the auxiliary supplementary materials. Requests for additional data or questions should be made to the corresponding author.